\documentclass[preprint,12pt,authoryear]{elsarticle}
\usepackage{cmap}
\usepackage[T1]{fontenc}
\usepackage{lmodern}
\input{glyphtounicode}
\ifdefined\pdfgentounicode\pdfgentounicode=1\fi
\ifdefined\pdfinterwordspaceon\pdfinterwordspaceon\fi
\usepackage[utf8]{inputenc}
\usepackage{amsmath,amssymb,booktabs,tabularx,array,longtable,pdflscape,xcolor}
\usepackage{setspace}
\usepackage{lineno,xurl,placeins}
\usepackage{caption,subcaption}
\usepackage[hidelinks]{hyperref}

\journal{Journal of Hydrology}
\graphicspath{{figures/}}
\begin{document}
\begin{frontmatter}
\title{An upscaling framework for single-component PFAS adsorption in water-saturated porous media: Model development, calibration, and sensitivity analysis}

\author[a]{Sidian Chen}
\ead{sidianc@stanford.edu}

\author[b]{Bo Guo}
\ead{boguo@arizona.edu}

\author[c,d]{Tianyuan Zheng}
\ead{zhengtianyuan@ouc.edu.cn}

\affiliation[a]{%
organization={Department of Energy Science \& Engineering, Stanford University},
city={Stanford},
state={CA},
postcode={94305},
country={United States}
}

\affiliation[b]{organization={Department of Hydrology \& Atmospheric Sciences, University of Arizona},
           city={Tucson},
           state={AZ},
           postcode={85721},
          country={USA}}

\affiliation[c]{organization={College of Environmental Science and Engineering, Ocean University of China},
           city={Qingdao},
           postcode ={266100},
          country={China}}

\affiliation[d]{organization={Key Laboratory of Marine Environment and Ecology, Ministry of Education, Ocean University of China},
           city={Qingdao},
           postcode ={266100},
          country={China}}

\section*{Highlights}
\begin{itemize}
    \item Equilibrium pore-volume-weighted upscaling links pore-scale PFAS excess to porous-medium uptake.
    \item Model calibration with 757 observations across 17 porous materials, 10 PFASs, and 9 electrolytes.  
    \item Model--measurement discrepancy is most sensitive to hydrophobic interactions and accessible pore volume.
    \item Recalibrated PFAS--wall interactions reveal compensation among uncertain model inputs.

\end{itemize}

\begin{abstract}
Adsorption of per- and polyfluoroalkyl substances (PFAS) in water-saturated porous media depends on material properties, PFAS physicochemical properties, and water chemistry. Most studies either perform molecular simulations to resolve local interactions or conduct adsorption experiments to measure whole-material uptake. Recently, we developed a size-modified Poisson--Boltzmann (SMPB) model to connect molecular interactions with individual-pore adsorption. Here, we extend that single-pore description to a whole-material adsorption modeling framework. The framework assumes thermodynamic equilibrium (equal bulk electrochemical potentials) across accessible pores to calculate individual-pore PFAS concentration profiles and integrates pore-level adsorption excess over pore-volume weights to simulate whole-material uptake. We calibrate and evaluate the framework using 757 literature observations across 17 porous materials, 10 PFASs, and 9 electrolytes. With shared material inputs and fitted species-specific PFAS--wall attraction amplitudes, the framework reproduces the pooled experimental data with $R^2=0.947$ on log$_{10}$ scale. A global sensitivity analysis identifies interaction decay length, interaction magnitude, and accessible pore volume as the leading contributors to variance in model–measurement discrepancy. Alternative combinations of pore and surface parameters can reproduce similar adsorption behavior after refitting species-specific attraction amplitudes, highlighting parameter compensation. Overall, the framework provides a mechanistic tool to interpret adsorption measurements and formulate equilibrium adsorption relationships for PFAS transport models.
\par
\end{abstract}
\begin{keyword}
PFAS \sep Size-modified Poisson--Boltzmann equation \sep Thermodynamic equilibrium \sep Upscaling \sep Pore size distribution \sep Adsorption

\end{keyword}
\end{frontmatter}

\section{Introduction}
Adsorption of per- and polyfluoroalkyl substances (PFAS) on solid surfaces contributes to their storage and retention in water-saturated soils, aquifers, and treatment media \citep{Higgins2006,Higgins2007,russell2025combining}. The adsorption response depends on pore structure and accessibility, surface chemistry, PFAS physicochemical properties, and water chemistry \citep{jeon2011salinity,Park2020,Saeidi2020,Wang2023}. Their combined effects complicate the interpretation of adsorption measurements and the parameterization of PFAS transport models.

To investigate the mechanisms governing PFAS adsorption, molecular simulations have been widely used to examine interactions between PFAS molecules and solid surfaces. Molecular dynamics simulations have shown how surface chemistry, PFAS chain length, molecular aggregation, and cation coordination influence adsorption at mineral and clay--organic interfaces \citep{willemsen2021molecular,loganathan2022adsorption,luft2022properties}. While these studies improve mechanistic understanding of interfacial adsorption, their limited spatial scales and computational demands make direct estimation of whole-material uptake challenging.

A more direct and practical approach is to conduct batch adsorption experiments and develop empirical models to characterize PFAS adsorption at the material scale. Experiments have documented the effects of PFAS properties, adsorbent surface chemistry, pore structure, and solution conditions \citep{Higgins2006,Park2020,Saeidi2020,Hakimabadi2023,Dong2024}. Built upon experimental measurements, (semi-)empirical isotherms and data-driven relationships summarize observed uptake and its dependence on PFAS molecular structure, adsorbent properties, and water chemistry \citep{OchoaHerrera2008,Yu2009,YuHu2011,ersan2025machine}. Nevertheless, the fitted relationships often require additional calibration efforts when applied to different materials or solution conditions, and do not directly resolve the underlying pore-scale concentration distributions.

While molecular simulations and adsorption experiments provide complementary information, connecting molecular-scale interactions to material-scale uptake requires intermediate-scale theoretical frameworks. An early effort by \citet{Higgins2007} developed a free-energy-based sorption model incorporating hydrophobic and electrostatic contributions to describe the adsorption of anionic surfactants (including PFAS) in porous media, without explicitly resolving concentration profiles within individual pores. More recently, \citet{chen2026a} developed a size-modified Poisson--Boltzmann (SMPB) description of single-component PFAS adsorption in individual water-saturated pores, incorporating electrostatic interactions, hydrophobic wall attraction, and finite-size steric effects. The single-pore model links these molecular interactions to local PFAS distributions and adsorption excess, and identifies pore size and geometry as important controls. However, an individual pore does not represent the heterogeneous pore structure of a real pore material, particularly its pore-size distribution and aqueous-accessible pore volume. Consequently, single-pore adsorption excess cannot be compared directly with mass-normalized batch adsorption measurements without an additional upscaling study.

In this study, we upscale the SMPB-based single-pore adsorption model into a porous-medium equilibrium adsorption model by integrating pore-scale excess using pore-volume weights. 
We then calibrate the model against single-PFAS adsorption observations spanning diverse porous materials, PFAS species, concentrations, and electrolyte conditions. Finally, we assess how structural constraints and uncertain inputs affect model-data agreement and parameter interpretation.

\section{Mathematical model}\label{sec:model}

\subsection{Single-pore model}
\subsubsection{Governing equations in a single pore}
We describe the distributions of dissolved PFAS and background ions using the following SMPB model \citep{chen2026a}
\begin{equation}
 c_i(\mathbf r)=c_{i,b}\left[\frac{c_0(\mathbf r)}{c_{0,b}}\right]^{v_i/v_0}
 \exp\left[-\beta\left(n_i e\psi_e(\mathbf r)+\Delta G_{H,i}(\mathbf r)\right)\right],
 \label{eq:massaction}
\end{equation}
\begin{equation}
 \nabla^2\psi_e(\mathbf r)=-\frac{1}{\epsilon}\sum_{i=1}^{N_c}n_i e c_i(\mathbf r),
 \label{eq:poisson}
\end{equation}
where the subscript $i$ denotes the $i^{th}$ species; the subscript $b$ denotes the common bulk aqueous reference; $c_0$ is the molecular number density of the solvent (i.e., water); $c_i$ is the molecular number density of the $i^{th}$ species; $\mathbf r$ is the location of the species; $v_0$ is the excluded volume of the solvent (i.e., water), which satisfies $c_0v_0+\sum_{i=1}^{N_c}c_iv_i=1$; $v_i$ is the excluded volume; $N_c$ is the number of dissolved species, including PFAS and background ions; $\beta=(k_BT)^{-1}$, where $k_B$ is the Boltzmann constant and $T$ is temperature; $n_i$ is the signed charge number; $e$ is the elementary charge; $\psi_e$ is the electrostatic potential; $\Delta G_{H,i}$ is the species--wall hydrophobic interaction energy; $\epsilon=\epsilon_0\epsilon_r$, where $\epsilon_0$ is the vacuum permittivity and $\epsilon_r$ is the relative dielectric constant of water. For a slit or cylindrical pore with a phenomenological attractive surface layer, the hydrophobic interaction energy ($\Delta G_{H,i}$) is given by
\begin{equation}
 \Delta G_{H,i}(\mathbf r)=-\theta\rho_{s,0}C_{\mathrm{m},i}L_d \frac{a_i a_s}{2(a_i+a_s)}
 \int_{\partial\Omega_w}\exp\left[-\frac{\lVert\mathbf r_S-\mathbf r\rVert}{L_d}\right]dS,
 \label{eq:surfacekernel}
\end{equation}
where $\theta$ is the effective exposure normalization of hydrophobic sites, $\rho_{s,0}$ is the reference wall site density, $C_{\mathrm{m},i}$ is the species-specific amplitude, $L_d$ is the decay length of the hydrophobic interaction, $a_i$ is the solute diameter, $a_s$ is the diameter assigned to a hydrophobic wall site, and ${\mathbf r}_S$ is its location on the pore surface. Parameter notations, units, and assigned molecular properties are provided in the Supporting Information (Tables S1 and S2). We assume $\Delta G_{H,i}(\mathbf r) = 0$ for background ions. Here, the calibrated kernel integrates over the wall surface and a finite-depth solid-wall integral is not included. We also note that excluded-volume closures limit local occupancy \citep{borukhov2000,lu2011sizepnp}, but may not represent all ion-correlation effects \citep{chu_evaluation_2007}.

Equations~\eqref{eq:massaction} and ~\eqref{eq:poisson} represent the complete governing equations for ion concentrations and electrostatic potential in a single pore, which are discretized using a finite-volume method and solved by a Newton–Raphson method.

\subsubsection{Boundary conditions in a single pore}
To solve the model, we assume that each pore is in equilibrium with the same bulk solution and impose a fixed-charge boundary at the pore wall. The bulk species concentrations are fixed, $c_{i,b}=\mathrm{const}$, and satisfy electroneutrality, $\sum_{i=1}^{N_c}c_{i,b}n_i=0$. The bulk electrostatic potential defines the reference, $\psi_{e,b}=0$.

The electrostatic potential satisfies center symmetry, $\psi'_e(0)=0$, and prescribed wall charge, $\epsilon\,\mathbf n\cdot\nabla\psi_e|_{\partial\Omega_w}=\sigma$. Here $\mathbf n$ points outward from water into the solid, and $\sigma$ is the wall charge density. The wall lies at $z=H/2$ for a slit and $r=R$ for a cylinder. Material-dependent charge assumptions are specified in Section~\ref{sec:numerical-design}.

\subsection{Porous-medium model} \label{sec:material-scale-model}

At the porous-medium scale, we assume water-saturated pore spaces within the entire material. We further assume a common temperature and thermodynamic equilibrium throughout these pore domains and the external aqueous phase. The electrochemical potential of every species is therefore the same in all participating pores. Let the water-saturated accessible pore spaces comprise domains $\Omega_k$ with different pore geometries, sizes, and surface properties; we have
\begin{equation}
 \mu_{i,k}(\mathbf r)=\mu_{i,b}
 \qquad\text{for every accessible domain }k,
 \label{eq:commonmu}
\end{equation}
where $\mu_{i,k}$ and $\mu_{i,b}$ are the electrochemical potentials of $i^{th}$ species in domain $\Omega_k$ and in the bulk reservoir, respectively. All participating pores share the same reservoir electrochemical potential $\mu_{i,b}$ (or concentrations $c_{i,b}$), while their local profiles depend on geometry and wall properties. Accordingly, we can solve the pore-scale concentration and compute the pore-average number density via
\begin{equation}
 \overline{c}_{i,k}
 =\frac{1}{|\Omega_k|}\int_{\Omega_k}c_i(\mathbf r)\,dV,
 \label{eq:poreaverage}
\end{equation}
where $|\Omega_k|$ is the volume of domain $\Omega_k$.

To differentiate slit and cylindrical pores, we use $H_k=2h_k$ to denote the aperture of a slit pore and assign $R_k$ to the cylindrical pore radius. The average concentration in the $k^{th}$ accessible domain is given by  
\begin{equation}
 \overline{c}_{i,k}=\begin{cases}
 \displaystyle\frac{2}{H_k}\int_0^{H_k/2}c_i(z)\,dz,&\text{slit},\\[6pt]
 \displaystyle\frac{2}{R_k^2}\int_0^{R_k}c_i(r)r\,dr,&\text{cylinder}.
 \end{cases}
 \label{eq:geometryaverage}
\end{equation}

For a discrete pore size distribution, let $V_k$ be the geometric pore volume of class $k$ per unit dry adsorbent mass (cm$^3\cdot$g$^{-1}$), $\alpha_k$ its PFAS-accessible fraction, and $M_i$ the molar mass (g$\cdot$mol$^{-1}$). We can compute porous-medium adsorption excess (mg$\cdot$g$^{-1}$) by subtracting the bulk-filled reference from total pore inventory, which gives 
\begin{equation}
 q_i=M_i\sum_k\alpha_kV_k
 \frac{\overline{c}_{i,k}-c_{i,b}}{10^3N_A}.
 \label{eq:upscale-q}
\end{equation}
Note that we convert number density (m$^{-3}$) into molar density (mol$\cdot$L$^{-1}$) via a division of $10^3N_A$, where $N_A$ is the Avogadro constant. Here, we set $\alpha_k=1$ and retain the measured pore volumes. Control-volume quantities for relating reported uptake to pore excess are summarized in Table S3.

For a continuous pore size distribution, let $p_V(\ell)$ be the normalized volume-weighted distribution of full slit apertures or cylindrical diameters, with $\int p_V(\ell)\,d\ell=1$, and let $V_p$ be total geometric pore volume per unit dry mass. Then adsorption excess can be given by
\begin{equation}
 q_i=M_iV_p\int\alpha(\ell)
 \frac{\overline{c}_i(\ell;\boldsymbol\mu_{b,i})-c_{i,b}}{10^3N_A} p_V(\ell)\,d\ell,
 \label{eq:psdup-scale}
\end{equation}
Here, we set $\alpha_k=1$ and retain the measured pore volumes.

If pore size distributions are not available, an effective pore size is used to represent the characteristic pore size in the entire domain. For these single-domain cases, we use $\alpha=1$ and replace class volume by the fitted accessible volume $V_a$, which absorbs unresolved accessibility.

Finally, given adsorption excess ($q_i$), we can compute the adsorption coefficient ($K_{d,i}$) via
\begin{equation}
K_{d,i}=1000\,q_i/C_e,
\label{eq:upscale-kd}
\end{equation}
where $C_e$ is the equilibrium aqueous PFAS concentration in mg$\cdot$L$^{-1}$ and $K_{d,i}$ is in L$\cdot$kg$^{-1}$. The factor of 1000 converts g to kg. The common reservoir number density is $c_{i,b}=N_AC_e/M_i$.

If a post-experiment measurement is available, we can perform simulations with the measured $C_e$. If a closed-batch experiment is modeled, the initially clean adsorbents can be equilibrated with PFAS solutions of known initial concentration $C_0$. For such closed batch experiments, the equilibrium reservoir could instead be determined from $V_wC_0=V_wC_e+m_sq_i(C_e)$, where $V_w$ is the total equilibrating water volume in L, $m_s$ is dry adsorbent mass in g, and concentrations are in mg$\cdot$L$^{-1}$.

\section{Data acquisition and curation}\label{sec:data-acquisition}

We calibrate and evaluate the model using single-PFAS adsorption experiments from the literature. The dataset contains 17 material preparations (3 modified clays, 13 carbon materials, and 1 field soil), 10 PFASs (PFBA, PFPeA, PFHxA, PFHpA, PFOA, PFNA, PFBS, PFHxS, PFOS, and 6:2 FtSA), and 9 electrolytes. There are 787 source data, among which 757 are used as fitted observations. We retain experiments with one PFAS and inorganic electrolyte, including eligible experiments from studies that also involved PFAS mixtures. Organic-background experiments and duplicate reproductions are subject to future work. The data sources, exclusions, and eligibility are summarized in Tables S4 and S5.

We divide the material preparations into three main categories (i.e., modified clays, carbon materials, and field soil) and elaborate their corresponding data acquisition and curation processes in the following.

\subsection{Modified clay}\label{sec:data-clay-design}

The modified-clay dataset is obtained from Fig.~3 of \citet{Dong2024}. It contains 118 measurements, of which 25 are excluded because their locations cannot be extracted reliably. The investigated clay materials include ionic-liquid-modified Ca-rich montmorillonite (CaMTIL), Na-rich montmorillonite (NaMTIL), and vermiculite (VTIL). Adsorption experiments were separately performed for 8 PFAS (PFBA, PFHxA, PFHpA, PFOA, PFNA, PFBS, PFHxS, and PFOS) at pH 7, an adsorbent concentration of 0.25 g$\cdot$L$^{-1}$, 24 h contact, and $22\pm2$ $^\circ$C. Reported free interlayer openings of 1.00 and 0.81 nm anchor the pore sizes of CaMTIL and NaMTIL, respectively. Effective pore size is selected within a bounded range for all three clays. A measured VTIL pore size is not imposed and thus will be calibrated.

\subsection{Carbonaceous adsorbents}\label{sec:data-carbon-design}

The carbonaceous adsorbents include colloidal activated carbon (CAC), activated carbon fibers, and other commercial carbonaceous adsorbents such as synthetic polymer-derived Ambersorb \citep{ZhiLiu2015,Hakimabadi2023}. The datasets are grouped below according to whether pore size distributions are reported. The reported-volume group includes both the 10 other commercial carbonaceous adsorbents and ball-milled CAC. A reproduced dataset is counted once, even when it appears in more than one publication. Four datasets are collected as discussed below.

\subsubsection{Without reported pore size distributions}

The first dataset contains 78 single-PFAS measurements for 7 PFAS (PFBA, PFPeA, PFOA, 6:2 FtSA, PFBS, PFHxS, and PFOS) on polymer-containing and polymer-free CAC (Figure S2 of \citet{Hakimabadi2023}). The experiments used a 1 mM NaHCO$_3$ background, pH 7.5$\sim$8.5, and adsorbent concentrations of 0.1$\sim$0.7 g$\cdot$L$^{-1}$. Figure S7 of the same study supplies 65 additional unambiguous data points for sodium and calcium electrolytes on polymer-free CAC. Three sodium-series panels with ambiguous PFAS labels are archived and not fitted. Repeated controls are counted once.

The second dataset comprises 10 low-loading PFOS observations on polymer-free CAC from Figure S1 of \citet{Singh2024}. These replace 5 summarized observations from \citet{Hakimabadi2023}, yielding 88 baseline CAC observations without double counting.

\subsubsection{With reported pore size distributions}

The third dataset comes from single-PFAS PFOS and PFOA experiments on 10 carbonaceous adsorbents (Figure 2, Figure S4, and Table 1 of \citet{ZhiLiu2015}). The materials include activated carbon fibers (ACF15, ACF20, and ACF25), BPL, F400, WVB, BioNC, AquaNC, Ambersorb, and 1240C. Product names follow those of \citet{ZhiLiu2015}. Each PFAS was tested separately in 0.01 mol$\cdot$L$^{-1}$ NaCl at 25 $^\circ$C. Embedded workbooks and native chart caches supply 252 PFOS and 229 PFOA measurements. Two nonpositive PFOS values are ineligible for logarithmic fitting, leaving 479 fitted observations. Native PFOS equilibrium data extend beyond the initial-concentration range stated in the supporting methods. They are retained as plotted, and that source inconsistency remains unresolved. Five pore-volume intervals are reported in Table 1.

The last dataset comprises four PFASs (PFBA, PFBS, PFOA, and PFOS) on ball-milled colloidal activated carbon (CACBM) from Figure 5.4(c) of \citet{Kebede2026}. The experiments used 20 $^\circ$C, unadjusted pH 6.2, 30 mg$\cdot$L$^{-1}$ adsorbent, and 24 h contact. Of 17 recovered data points, 3 near-zero aqueous concentrations are unresolved within the extraction allowance and thus 14 are eligible for calibration. Concentrations and loadings reported in molar units are converted using the assigned PFAS molar masses. Micropore and mesopore volumes are reported in Table E.5 of \citet{Kebede2026}. 

\subsection{Field soil}\label{sec:data-soil-design}

The soil dataset consists of 18 single-PFAS PFBS, PFOA, and PFOS observations from Figure 4.2 of \citet{Kebede2026}. The experiments were performed with 72 h contact and 0.01 mol$\cdot$L$^{-1}$ CaCl$_2$. 

We normalize concentrations and adsorption excess to mg$\cdot$L$^{-1}$ and mg$\cdot$g$^{-1}$. Datasets and source figures are summarized in Tables S4 and S5. All data exclusions were made before calibration on extraction-quality or positivity grounds.

\section{Numerical experimental design}\label{sec:numerical-design}

We design simulations corresponding to the curated single-PFAS adsorption experiments. The model inputs and calibration are discussed below.

\subsection{Model inputs}\label{sec:input-design}
\subsubsection{Modified clay}\label{sec:clay-design}

While layered structures motivate slit-pore representations for modified clay \citep{Jin2013}, we evaluate both slit and cylindrical alternatives with sizes and accessible volumes shared across 8 PFAS. In particular, CaMTIL sizes span 0.8$\sim$1.2 nm, NaMTIL 0.65$\sim$1.0 nm and VTIL 0.5$\sim$3 nm. Their accessible volumes span 0.02$\sim$0.5 cm$^3\cdot$g$^{-1}$. The temperature is 295.15 K. Effective monovalent salt concentrations are not reported and thus are sampled within $10^{-5}$$\sim$0.01 mol$\cdot$L$^{-1}$.

\subsubsection{Carbonaceous adsorbents}\label{sec:carbon-design}

While graphitic-wall models motivate slit-pore idealizations for carbonaceous adsorbents \citep{Jagiello2013}, we also evaluate both slit and cylindrical alternatives. The remaining assumptions are grouped below by structural information.

\paragraph{Without reported pore size distributions}

 The work of \citet{Hakimabadi2023} was done using the 0.001 mol$\cdot$L$^{-1}$ bicarbonate background, which is modeled by effective monovalent ions. In the 4 calcium-series cases, PFOS and PFOA share a material parameterization within each condition. Added Ca$^{2+}$ is resolved explicitly. Its countercharge is represented by effective monovalent anions because a separate ion-specific counteranion interaction was not established. Sodium additions are 1, 10, and 100 mmol$\cdot$L$^{-1}$ above the bicarbonate background. Temperature is approximated as 298.15 K. We calibrate the models for polymer-containing and polymer-free CAC separately using assumed effective sizes of 0.5$\sim$3 nm and accessible volumes of 0.05$\sim$1.5 cm$^3\cdot$g$^{-1}$.

 The ten PFOS observations from \citet{Singh2024} are assigned to the polymer-free baseline case and use the same material parameters as its other PFAS series. They are not assigned an additional material parameterization.

\paragraph{With reported pore size distributions}

For the 10 carbonaceous adsorbents of \citet{ZhiLiu2015}, reported pore volumes in the width intervals below 0.8, 0.8$\sim$2, 2$\sim$10, 10$\sim$20, and above 20 nm are integrated using Equation~\eqref{eq:upscale-q}. We bound the unresolved open intervals at 0.4 and 80 nm and use one representative width per nonzero bin. We use a common sampled quantile to place the representative widths logarithmically within their intervals. The reported pore volumes are preserved. A width-control parameter has nominal value 0.6 nm and sampled range 0.4$\sim$0.79 nm. Its common quantile maps to the representative widths within every bin, as specified in the SI. These within-bin closures are assumed. The reported total volume is held fixed.

Gas adsorption and other porosimetry methods probe different structural ranges \citep{kuila2013}, while tailored-carbon experiments show pore-structure effects on PFOA adsorption \citep{liu2024pore}. The electrolyte is fixed at 0.01 mol$\cdot$L$^{-1}$ NaCl. Charge, decay length, and the two species amplitudes remain material-specific fitted or selected inputs.

The CACBM used by \citet{Kebede2026} contains both micropores and mesopores with volumes of 0.250 and 0.089 cm$^3\cdot$g$^{-1}$, respectively. The pore sizes are constrained to 0.4$\sim$2 and 2$\sim$50 nm. Because the isotherm pH 6.2 exceeds the reported pH$_{\mathrm{PZC}}$ of 5.90, the surface charge is negative and its magnitude uses the same sampled bounds as the positive-charge cases. The unspecified inorganic background is sampled as an effective 1:1 electrolyte within $10^{-5}$$\sim$0.01 mol$\cdot$L$^{-1}$.

\subsubsection{Field soil}\label{sec:soil-design}

In the field soil used by \citet{Kebede2026}, the pore spaces are respectively represented by cylindrical and slit alternatives due to the existence of granular-capillary and angular or layered analogies \citep{Tuller1999,Wei2013}. The pore size spans 1$\sim$100 nm and accessible volume $10^{-4}$$\sim$0.1 cm$^3\cdot$g$^{-1}$. The reported 0.01 mol$\cdot$L$^{-1}$ CaCl$_2$ is represented explicitly by Ca$^{2+}$ and Cl$^-$, with background ionic strength 0.03 mol$\cdot$L$^{-1}$. Temperature is approximated as 298.15\,K. Fixed inputs and selected or fitted quantities are presented in Table~\ref{tab:calibrated-parameters}.

\subsection{Model calibration}\label{sec:calibration-design}

We indicate the selected or fitted quantities in Table~\ref{tab:calibrated-parameters}, along with their sampled ranges, source values, and parameter counts in Tables S6$\sim$S11.

\begin{table}[!htbp]\centering\singlespacing\small
\setlength{\tabcolsep}{4pt}\renewcommand{\arraystretch}{1.2}
\caption{Fixed and calibrated model inputs for each material category. We fix molecular properties, $\theta=1$, and the assigned surface-charge sign throughout calibration. The surface charge is negative for CACBM and field soil, while positive for all other materials (Table~S12). Here, $H$ and $D$ denote the full slit aperture and cylindrical pore diameter, respectively; $C_s$ is the effective background electrolyte concentration; PSD is the pore size distribution; and $d_*$ controls the representative pore size assigned within each reported PSD interval. 
}\label{tab:calibrated-parameters}
\begin{tabularx}{\textwidth}{@{}>{\raggedright\arraybackslash}p{.26\textwidth}>{\raggedright\arraybackslash}X>{\raggedright\arraybackslash}X@{}}
\toprule Dataset & Fixed inputs & Selected or fitted parameters\\\midrule
Modified clays & $T$, assigned $v_i$, $a_i$ & $H$ or $D$, $V_a$, $C_s$, $\sigma$, $L_d$, $C_{\mathrm m,i}$\\
CAC preparations & $T$, $C_s$, assigned $v_i$, $a_i$ & $H$ or $D$, $V_a$, $\sigma$, $L_d$, $C_{\mathrm m,i}$\\
CAC electrolyte cases & $T$, $C_s$, added salt/Ca$^{2+}$ & $H$ or $D$, $V_a$, $\sigma$, $L_d$, $C_{\mathrm m,i}$\\
Other carbonaceous adsorbents & $T$, $C_s$, PSD & $d_*$, $\sigma$, $L_d$, $C_{\mathrm m,i}$\\
CACBM & $T$, PSD, charge sign & $d_*$, $C_s$, $|\sigma|$, $L_d$, $C_{\mathrm m,i}$\\
Field soil & $T$, CaCl$_2$ background & $H$ or $D$, $V_a$, $\sigma$, $L_d$, $C_{\mathrm m,i}$\\
\bottomrule\end{tabularx}\end{table}

For each material--condition case, we evaluate one nominal member and 16 Latin hypercube draws per geometry, giving 34 scenarios per case and 816 in total. The same normalized design is reused across materials. Unknown size, accessible volume, electrolyte, charge magnitude, and decay length are sampled log-uniformly where applicable. Reported bin volumes and known electrolyte inputs remain fixed. Charge magnitude spans $10^{-4}$--$0.05$ C$\cdot$m$^{-2}$ and decay length spans 0.3--1.5 nm. Positive surface charge is supported by the presence of cationic modifiers in the modified clays and assumed as an effective anion-attracting charge for most carbonaceous adsorbents. Negative surface charge is assigned to CACBM because the experimental pH exceeds the reported point of zero charge, and to field soil as a modeling assumption (Table~S12). Thus, fitted attraction amplitudes and charge magnitudes are conditional on the assigned surface-charge sign.

Each species amplitude is fitted in logarithmic coordinates by bounded least squares, with an initial value of 0.001 N$\cdot$m$^{-1}$ and at most 32 evaluations. Because all materials in the present dataset contain carbon-bearing constituents and $\theta$ cannot be separated from $C_{\mathrm m,i}$ by calibration, we set $\theta=1$ for all cases. These constituents include organic clay modifiers, carbon adsorbents, and the soil organic matter described by the source \citep{Dong2024,Kebede2026}. This is an effective normalization, not a measurement of complete hydrophobic coverage. Species-specific amplitudes are fitted within $10^{-8}$$\sim$2 N$\cdot$m$^{-1}$. We select shared material parameters from the sampled scenarios rather than optimize them jointly without bounds. The objective is
\begin{equation}
J_m=\frac{1}{N_s}\sum_{i=1}^{N_s}\frac{1}{N_i}\sum_{j=1}^{N_i}\left[\ln(q_{ij}^{\rm model}/q_{ij}^{\rm obs})\right]^2,\label{eq:score}
\end{equation}
We report the same objective on the log$_{10}$ scale as $E_m=\sqrt{J_m}/\ln(10)$. Here $N_s$ is the species count and $N_i$ its observation count. Equal species weights prevent densely sampled compounds from dominating. Positive residuals indicate overestimation, and $10^{E_m}$ is a multiplicative error scale. For the pooled parity comparison, we also calculate $R^2=1-\sum_j(y_j-\widehat y_j)^2/\sum_j(y_j-\bar y)^2$, where $y_j=\log_{10}q_j^{\rm obs}$ and $\widehat y_j=\log_{10}q_j^{\rm model}$.

To examine how variations in uncertain model inputs affect adsorption predictions, we construct pointwise prediction envelopes from the 34 scenarios generated for each material--condition case. The uncertain parameters are varied within prescribed ranges based on available experimental information and modeling assumptions (Tables S6--S11). For each scenario, the species-specific PFAS--wall attraction amplitudes are refitted to the experimental measurements. The resulting envelopes represent the range of predictions across recalibrated scenarios rather than statistical confidence or predictive intervals.


\subsection{Global sensitivity analysis}\label{sec:global-uncertainty}

To assess the sensitivity of model performance to uncertain physical inputs without parameter compensation through recalibration, we perform a variance-based global sensitivity analysis using the Sobol method \citep{sobol2001global,Saltelli2010}. Attraction amplitudes and material inputs are varied jointly without refitting. Seven input groups are considered: species-specific interaction magnitudes ($C_{\mathrm m,i}$), pore size or its distribution, surface-charge magnitude, interaction decay length, accessible volume, background electrolyte, and geometry. Reported pore volumes, known solution chemistry, assigned charge signs, molecular properties, temperature, and $\theta=1$ are held fixed.

For each uncertain positive input with selected value $p^*$, we sample from a log-uniform distribution over $[\max(p_L,0.1p^*),\min(p_U,10p^*)]$, where $p_L$ and $p_U$ denote the lower and upper bounds of the admissible parameter ranges specified previously (Tables S6--S11). 
The factors of 0.1 and 10 define an order-of-magnitude perturbation below and above the selected value on a logarithmic scale, allowing us to explore substantial parameter variations while respecting the prescribed bounds. This perturbation range and the equal probabilities assigned to slit and cylindrical geometries are exploratory assumptions rather than experimentally determined uncertainty distributions. Species-specific attraction amplitudes are sampled independently within each PFAS group, whereas material inputs are shared across species within each case. Material–condition cases are sampled independently. The resulting input distributions are summarized in Table S13.

For each material–species series, model discrepancy is quantified as
\begin{equation}
\mathcal E_{mi}=\log_{10}\left[1+\frac{\sqrt{N_i^{-1}\sum_j(q^{\rm model}_{mij}-q^{\rm obs}_{mij})^2}}{\overline q^{\rm obs}_{mi}}\right],
\label{eq:sensitivity-error}
\end{equation}
where $\overline q^{\rm obs}_{mi}$ denotes the mean measured uptake. This indicator remains defined when simulated excess uptake is negative, as may occur under repulsive-wall conditions, and weights residuals differently from the logarithmic calibration objective. Species-level indicators are averaged equally within each material, while the pooled indicator assigns equal weight to all 76 series. For independently sampled cases, variance components are combined using squared case weights rather than by directly averaging sensitivity indices.

We estimate the Sobol sensitivity indices using scrambled Sobol sampling to quantify the contributions of the seven input groups to variations in model–measurement discrepancy \citep{Saltelli2010}. For each material–condition case, two sampling matrices and seven additional matrices formed by exchanging one input group at a time are used to estimate the sensitivity indices. With a base sample size of $N$, this design requires $N(7+2)$ model evaluations per case. Input groups that are fixed within a given case are retained in the sampling design but have zero sensitivity.

Because the Sobol analysis requires a large number of model evaluations, we construct Gaussian-process emulators to reduce the computational cost of direct SMPB simulations \citep{RasmussenWilliams2006}. We first run the SMPB model for sampled combinations of input parameters to calculate PFAS adsorption at the equilibrium concentrations reported in the experiments. These simulation results are used to train the emulators, which approximate SMPB predictions for new parameter combinations without repeatedly solving the governing equations. Separate emulators are developed for each PFAS species and pore geometry using Gaussian-process regression with Mat\'ern covariance functions.

We initially generate 1,024 training scenarios per case and validate the emulators against 32 direct SMPB simulations per case. Based on this validation, the training sets are expanded to 2,048 scenarios in five cases, yielding 29,696 retained training scenarios across all 24 cases. The refined emulators are subsequently evaluated against a fresh set of 32 direct simulations per case. The trained emulators are then used to predict adsorption for the parameter combinations generated by the Sobol sampling design. These predictions are compared with experimental measurements to calculate the model--measurement discrepancy (Equation~\ref{eq:sensitivity-error}), which serves as the output of the sensitivity analysis.

We use a base sample size of 16,384 for the Sobol analysis, requiring 147,456 emulator evaluations per case and 3,538,944 evaluations across all 24 cases. Numerical convergence is assessed by increasing the sample size and examining the stability of the resulting sensitivity indices, as discussed in Section~5.5.

\section{Results and analysis}

We calibrate the material-scale model against adsorption measurements for modified clays, carbonaceous adsorbents, and field soil. We then compare the fitted behavior across materials and examine how uncertainty in pore structure and interfacial interactions affects the inferred adsorption response. The results and analysis are discussed below.


\subsection{Adsorption on modified-clay}\label{sec:clay-results}
\begin{figure}[!htbp]\centering
\includegraphics[width=1.0\textwidth]{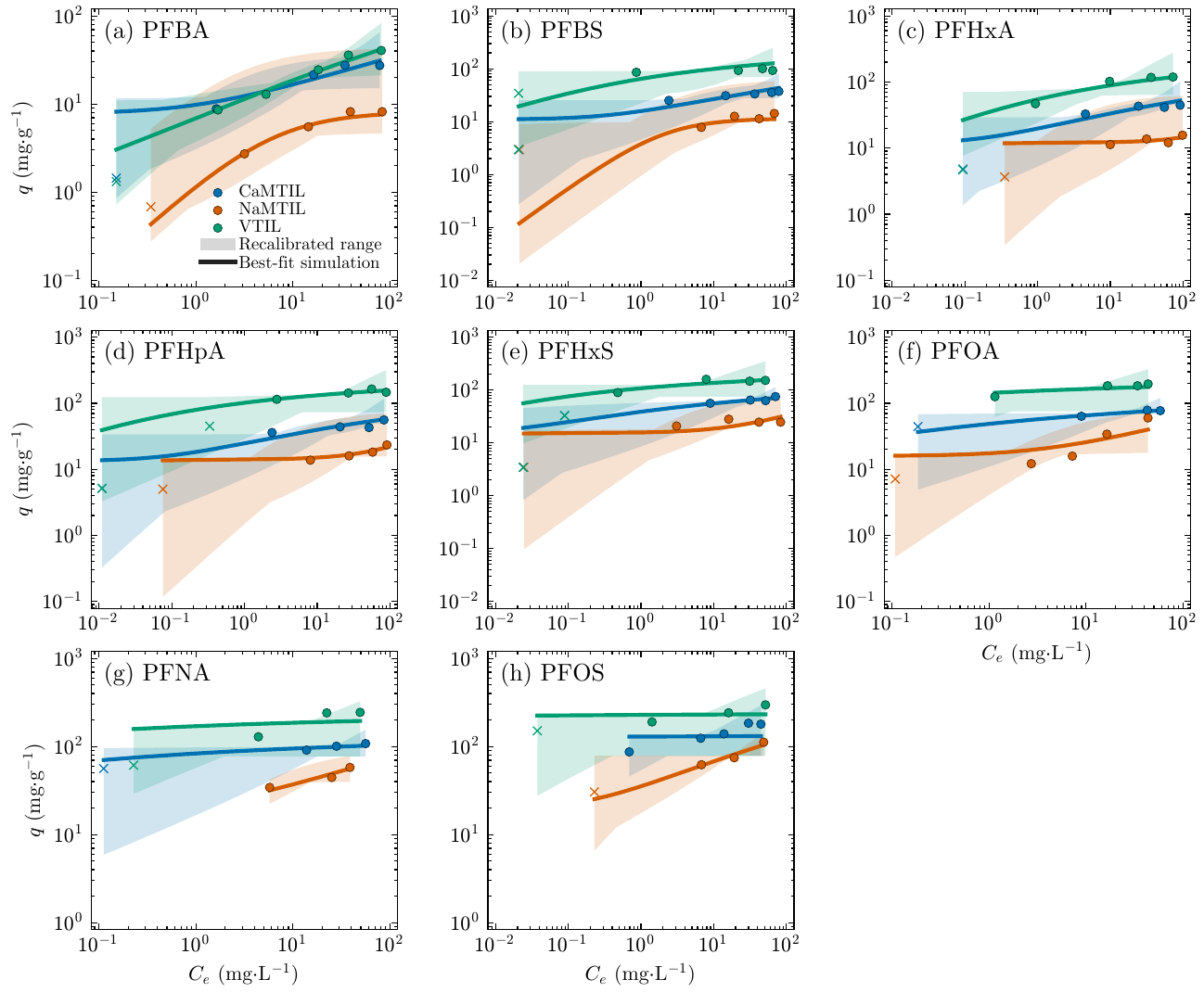}
\caption{Modeling single-PFAS modified-clay measurements from \citet{Dong2024}. Symbols show measurements. Solid curves show best-fit simulations. Shading shows recalibrated scenario envelopes over 34 slit/cylinder scenarios per material. Series-colored crosses identify extraction-quality exclusions. CaMTIL, NaMTIL, and VTIL denote ionic-liquid-modified Ca-rich montmorillonite, Na-rich montmorillonite, and vermiculite, respectively.}\label{fig:01}
\end{figure}

We first calibrate the model using eight single-PFAS adsorption series for each of the three ionic-liquid-modified clays (Figure~\ref{fig:01}). Within each material, the PFAS series share an effective pore-domain description, while compound-dependent interaction parameters account for differences in affinity (Table~\ref{tab:calibrated-parameters}). After calibration, the simulated adsorption curves closely follow the measured concentration dependence: the best-fit equal-species root-mean-square log$_{10}$ errors are 0.063 for CaMTIL, 0.078 for NaMTIL, and 0.071 for VTIL. This agreement suggests that a common effective pore environment, combined with species-dependent wall interactions, can represent the observed adsorption behavior across the fitted PFAS series.

We further examine whether the adsorption measurements can distinguish between slit and cylindrical pore geometries. For CaMTIL and NaMTIL, the best-fitting slit scenarios yield $\log_{10}$ errors of 0.065 and 0.082, respectively, only marginally higher than those of the selected cylindrical scenarios (0.063 and 0.078). For VTIL, the two geometries provide nearly identical fits. However, comparable fitting performance does not imply that pore geometry has a negligible physical effect. At the same nominal pore size and accessible volume, cylindrical pores have twice the surface-to-volume ratio of slit pores, resulting in different wetted surface areas and total wall charges for a given surface charge density. The similar fitting errors therefore suggest that differences in geometric effects can be offset by adjustments in other model parameters, particularly the fitted PFAS--wall interaction amplitudes. Consequently, the comparable fits across both geometries highlight the flexibility of the modeling framework in reproducing the observed adsorption behavior, while suggesting that pore geometry and interfacial parameters may compensate for one another during calibration.

\subsection{Adsorption on carbonaceous adsorbents}\label{sec:carbon-results}

\subsubsection{Without reported pore size distributions}

\begin{figure}[!htbp]\centering
\includegraphics[width=0.667\textwidth]{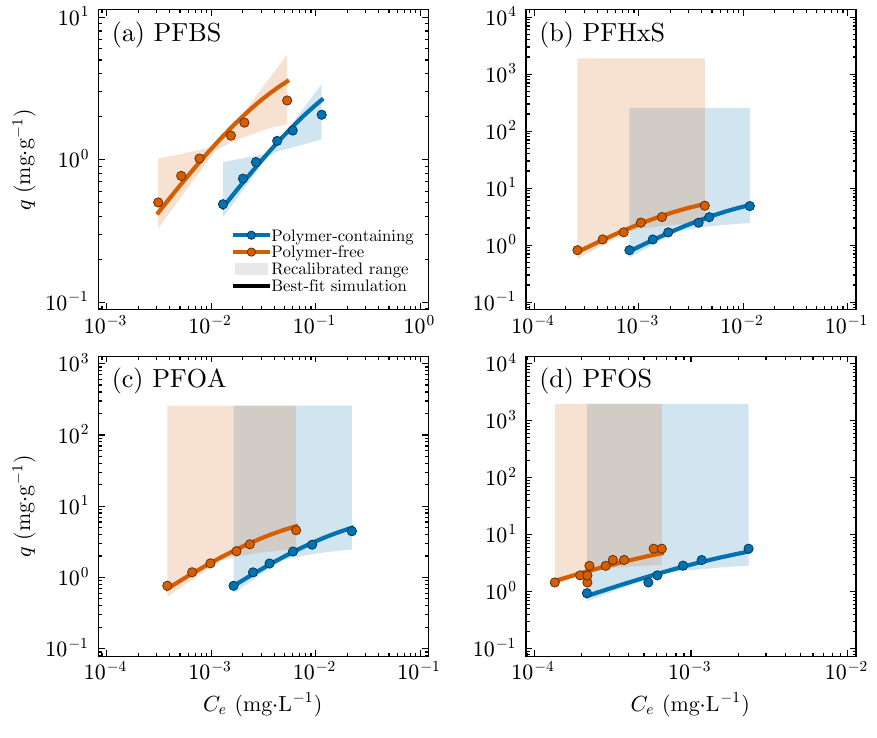}
\caption{Modeling single-PFAS CAC measurements from \citet{Hakimabadi2023} and \citet{Singh2024}. 
Effective pore sizes and accessible pore volumes are calibrated. Colors distinguish polymer-containing and polymer-free preparations. Symbols show measurements. Solid lines show best-fit simulations. Shading shows recalibrated scenario envelopes over 34 scenarios per preparation.}\label{fig:02}
\end{figure}

We next evaluate the applicability of the upscaling framework to PFAS adsorption on CACs. Because pore size distributions are unavailable for the two CAC preparations, we calibrate separate effective pore domains for the polymer-containing and polymer-free materials. The resulting best-fit equal-species $\log_{10}$ errors are 0.057 and 0.072, respectively, indicating good agreement with the measured adsorption behavior (Figures~\ref{fig:02} and~\ref{fig:expanded-cac}). The polymer-containing preparation favors a cylindrical pore representation, while the polymer-free preparation favors a slit pore, with selected effective pore sizes of 0.74 and 0.52 nm and accessible pore volumes of 0.077 and 0.076 cm$^3\cdot$g$^{-1}$, respectively.

We further examine the model performance under different electrolyte conditions. The separately calibrated electrolyte cases yield $\log_{10}$ errors ranging from 0.095 to 0.237 (Figures~\ref{fig:expanded-ca} and \ref{fig:expanded-na}). Although the selected parameters vary across conditions for the same CAC material (Table~S7), these differences reflect condition-specific effective parameterizations rather than necessarily indicating salt-induced changes in pore structure. Notably, all three NaCl cases select the same cylindrical pore scenario, with differences captured entirely by the fitted PFOS--wall interaction amplitudes of 0.0144, 0.0163, and 0.0206 N$\cdot$m$^{-1}$ at 1, 10, and 100 mM, respectively. These results illustrate that adjustments in interfacial interaction parameters can accommodate changes in electrolyte conditions within a common effective pore representation.

Despite the generally close agreement, PFBA on polymer-containing CAC exhibits a notable mismatch in curve shape (Figure~\ref{fig:expanded-cac}b). The measured log--log slope is approximately 2.83, compared with 0.90 for the selected fit. Independent characterization of the adsorption environments could help refine the constant-amplitude, shared-domain representation. This discrepancy also motivates examining omitted interfacial interactions, without establishing a unique molecular explanation. 

\subsubsection{With reported pore size distributions}\label{sec:binned-results}

\begin{figure}[!htbp]\centering
\includegraphics[width=1.0\textwidth]{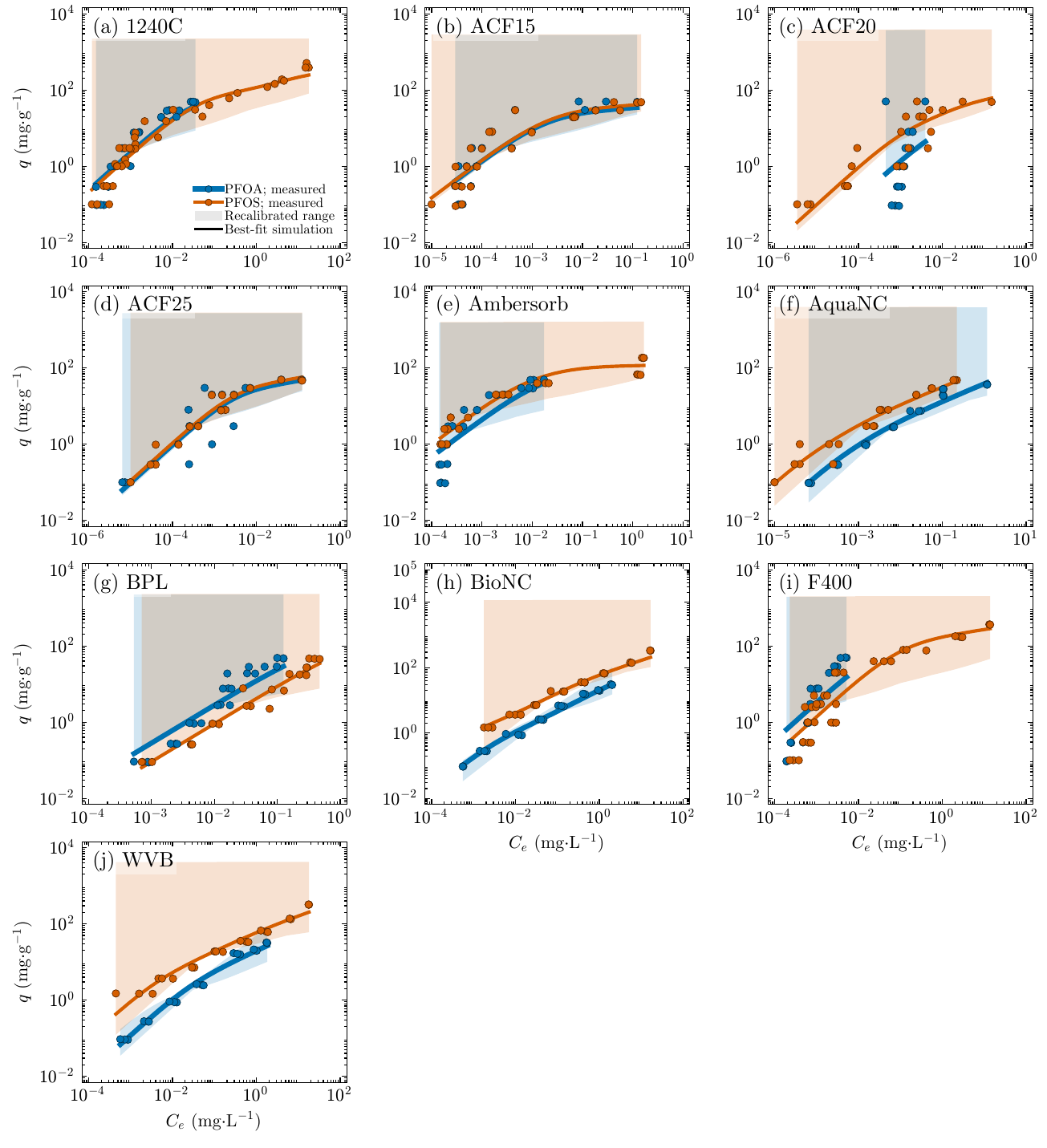}
\caption{Modeling single-PFAS measurements on ten carbonaceous adsorbents from \citet{ZhiLiu2015}. Reported pore size distributions are integrated. Symbols show native experimental observations. Solid curves show best-fit simulations. Shading indicates the range of adsorption predictions across recalibrated parameter scenarios.}
\label{fig:binned}
\end{figure}

\begin{figure}[!htbp]
\centering\includegraphics[width=0.781093462\textwidth]{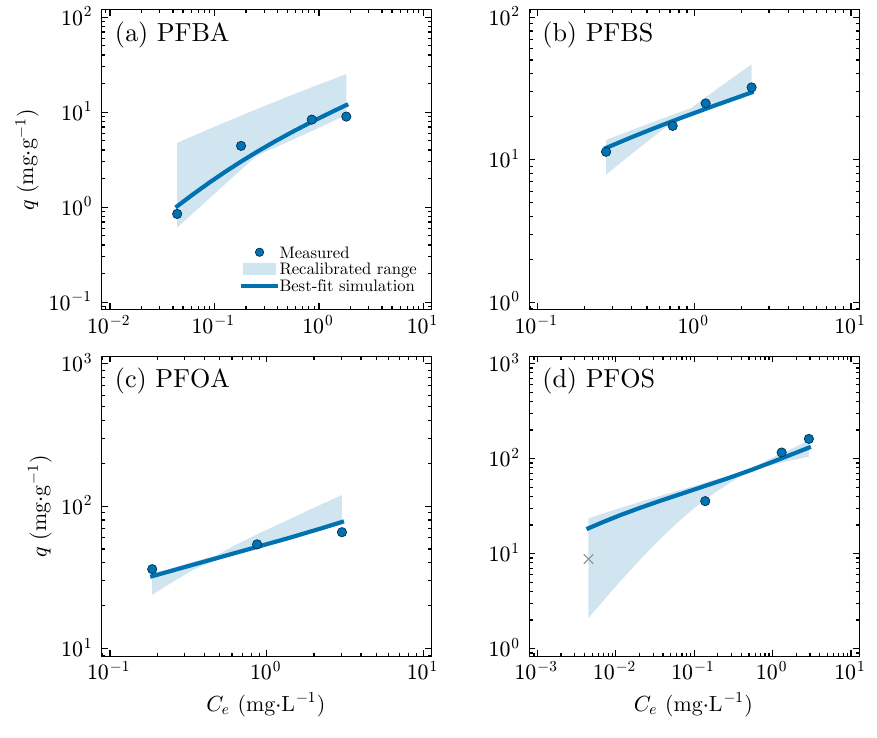}
\caption{Modeling single-PFAS CACBM measurements from \citet{Kebede2026}. Reported pore size distributions are integrated. Blue symbols show measurements. Blue curves show best-fit simulations. Blue shading indicates the range of adsorption predictions across recalibrated parameter scenarios.}
\label{fig:expanded-cacbm}
\end{figure}

To examine the role of pore structure, we perform upscaling calculations for materials with independently reported pore size distributions. Figure~\ref{fig:binned} compares the simulated and measured PFOS and PFOA adsorption for 10 carbonaceous adsorbents, with pore size distributions fixed at their experimentally reported values. The best-fit equal-species $\log_{10}$ errors range from 0.089 to 0.623, with BioNC exhibiting the smallest error and ACF20 the largest. F400 also shows a relatively large error of 0.452. Although these errors are generally higher than those obtained for the effective-domain cases, the datasets differ in several important respects, including the number of observations, the presence of replicates, the concentration ranges examined, and their experimental sources. Consequently, the differences in fitting performance cannot be attributed solely to the constraints imposed by the reported pore size distributions. A direct comparison with unconstrained effective-domain fits using the same datasets would help quantify the influence of these structural constraints. In contrast, the CACBM dataset, also modeled using reported pore volumes, yields a relatively low $\log_{10}$ error of 0.085 (Figure~\ref{fig:expanded-cacbm}), further demonstrating that good agreement can be achieved with independently constrained pore-volume information.

\subsection{Adsorption on field soil}
\label{sec:soil-results}

\begin{figure}[!htbp]\centering
\includegraphics[width=1.0\textwidth]{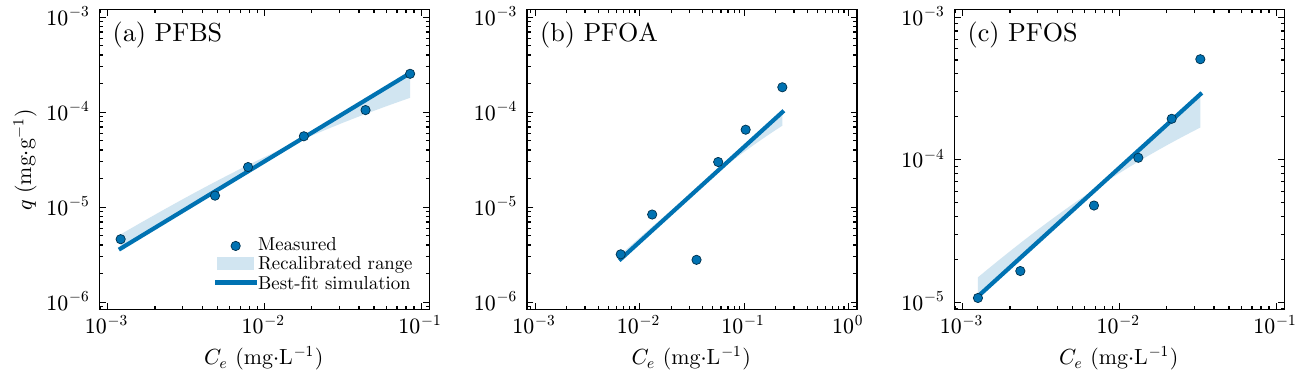}
\caption{Modeling single-PFAS field-soil measurements from \citet{Kebede2026}. Symbols show measurements. Solid curves show best-fit simulations with explicit divalent calcium. Shading shows recalibrated scenario envelope over 34 scenarios.}\label{fig:03}
\end{figure}

Finally, we evaluate the upscaling framework for PFAS adsorption in field soil. Both cylindrical and slit-pore representations yield an equal-species $\log_{10}$ error of 0.208 across 18 observations (Figure~\ref{fig:03}). The selected cylindrical representation has an effective diameter of 8.5 nm and an accessible volume of 0.045 cm$^3\cdot$g$^{-1}$. The species-specific $\log_{10}$ RMSE values are 0.064 for PFBS, 0.117 for PFOS, and 0.335 for PFOA, indicating closer agreement for PFBS and PFOS. The bulk-filled pore reference reaches 56.3\% of the observed soil uptake, highlighting the importance of distinguishing pore inventory from adsorption excess. The fitted parameters remain conditional on the unresolved uptake-volume convention and effective representation of organic-carbon partitioning through PFAS--wall attraction. Despite these simplifications, the results illustrate the potential applicability of the framework to natural porous materials while highlighting the value of independent characterization of soil pore structure and surface properties.

\subsection{Model performance across diverse materials}\label{sec:pooled-performance}
\begin{figure}[!htbp]\centering
\includegraphics[width=0.5\textwidth]{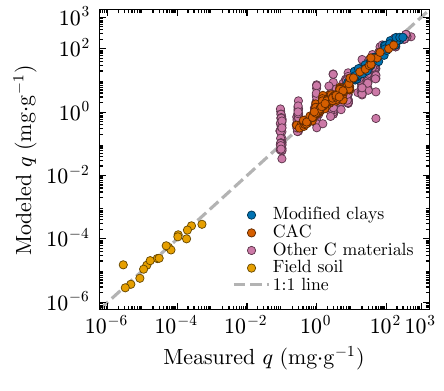}
\caption{Best-fit simulations versus measurements for all 757 single-PFAS observations. The legend entry CAC includes the colloidal activated carbon preparations, their electrolyte cases, and CACBM. The legend entry ``Other C materials'' denotes the ten carbonaceous adsorbents from \citet{ZhiLiu2015}, including activated carbon fibers and synthetic polymer-derived Ambersorb.}\label{fig:04}
\end{figure}

Having examined the individual material groups, we further assess the overall performance of the calibrated model across all 757 observations (Figure~\ref{fig:04}). Species-specific fitting errors and interaction amplitudes are reported in Table S14. The model achieves an in-sample pooled $R^2$ of 0.947 on the log$_{10}$ scale (0.881 on the linear scale), indicating generally good agreement between simulated and measured adsorption across diverse materials and PFAS species. However, material-level equal-species log$_{10}$ errors range from 0.057 to 0.623, revealing substantial differences in calibration performance among materials. In particular, the model provides closer agreement for modified clays and the two CAC preparations represented by effective pore domains, whereas larger deviations occur for several carbonaceous adsorbents with reported pore size distributions. These results demonstrate that the proposed upscaling framework can reproduce a broad range of measured adsorption behavior, although its performance depends on the material representation and available structural constraints. Because species-specific attraction amplitudes are calibrated separately, the pooled agreement does not necessarily indicate that the underlying pore-scale parameters are uniquely constrained. This motivates the following sensitivity analyses.

\subsection{Model sensitivity analysis}\label{sec:uncertainty-results}

To examine parameter compensation suggested by the calibration results, we compare predictions from 34 alternative scenarios for each material--condition case, with species-specific PFAS--wall attraction amplitudes refitted in each scenario. The resulting pointwise envelopes (labeled as ``Recalibrated range'' in Figures~1--5 and A.1--A.3) are generally narrow, indicating that adjustments in attraction amplitudes can compensate for variations in pore structure and surface properties. Consequently, different parameter combinations can reproduce similar adsorption behavior, and the envelopes should be interpreted as ranges across recalibrated scenarios rather than statistical confidence or predictive intervals. Some selected parameters also lie at the boundaries of the sampled ranges (Tables S6 and S8), highlighting the influence of the explored parameter space on calibration results.

\begin{figure}[!htbp]
\centering
\includegraphics[width=\textwidth]{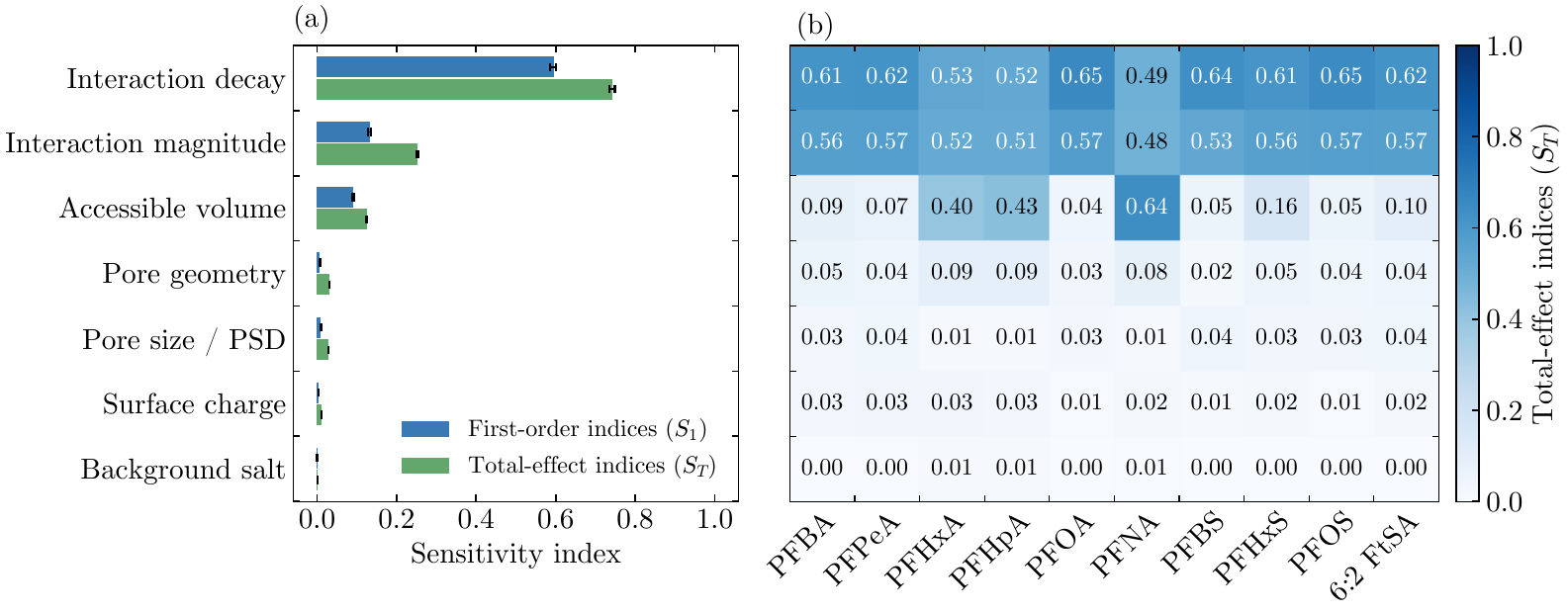}
\caption{Sobol sensitivity of adsorption model--measurement discrepancy under exploratory input distributions (Table S13). (a) Pooled first-order ($S_1$) and total-effect ($S_T$) indices, with 95\% paired-bootstrap intervals for numerical estimator variability. (b) Species-specific total effects across all fitted observations for each compound. The discrepancy indicator is defined in Equation~\ref{eq:sensitivity-error}. Model inputs are varied without refitting, and independent material cases are combined through their variance components. Fixed input groups have zero sensitivity.}
\label{fig:sobol}
\end{figure}

To assess the influence of individual physical inputs without such parameter compensation, we perform a forward Sobol sensitivity analysis in which parameters are varied without refitting (Figure~\ref{fig:sobol}). The interaction decay length is the dominant contributor to variance in the model--measurement discrepancy indicator, with first-order and total-effect indices of $S_1=0.595$ and $S_T=0.743$, respectively. Interaction magnitude ($S_1=0.132$, $S_T=0.253$) and accessible pore volume ($S_1=0.090$, $S_T=0.125$) are the next largest contributors. In comparison, pore geometry, pore-size control, surface-charge magnitude, and background electrolyte have smaller total-effect indices of 0.031, 0.029, 0.011, and 0.0006, respectively. These results highlight the importance of the spatial extent and strength of PFAS--wall interactions in controlling model performance under the assumed input distributions.

We finally assess the numerical reliability of the sensitivity estimates through sample-size convergence, emulator verification, and spatial-discretization tests. We observe that increasing the Sobol base sample size from 8,192 to 16,384 changes the sensitivity indices by at most 0.0052, while halving the emulator training density changes them by no more than 0.0091. Independent comparisons with direct SMPB simulations yield a discrepancy-indicator $R^2\geq0.997$, and increasing the spatial resolution from 40 to 80 cells changes the indicator by at most 0.0041. These results support the numerical stability of the reported sensitivity rankings.


\section{Discussion}\label{sec:discussion}

\subsection{An upscaling framework for single-component PFAS adsorption in porous media}

We develop a mechanistic framework that connects pore-resolved PFAS concentration distributions to equilibrium adsorption at the porous-medium scale. Previous approaches have provided molecular-level descriptions of PFAS--surface interactions, pore-scale adsorption models, or empirical and thermodynamic relationships for material-scale uptake. However, explicitly connecting electrostatic, hydrophobic, and finite-size steric interactions within individual pores to mass-normalized adsorption in heterogeneous porous materials remains challenging. Building on the single-pore size-modified Poisson--Boltzmann (SMPB) model, we address this gap by integrating pore-scale adsorption excess over the aqueous-accessible pore volume under a common equilibrium electrochemical potential.

A key feature of the formulation is the distinction between the total PFAS inventory within water-filled pores and the adsorption excess relative to a bulk-filled reference state. This distinction allows pore-scale concentration profiles to be expressed as material-scale adsorption quantities and compared with batch measurements, subject to consistent experimental uptake conventions. The framework accommodates both effective pore domains and experimentally reported pore size distributions, providing a common formulation for materials with different levels of structural characterization. It also establishes a physically based equilibrium storage relationship that can potentially be incorporated into porous-media transport models.

\subsection{Calibration performance and implications}

The framework reproduces a broad range of single-PFAS adsorption measurements across different materials and aqueous conditions. Calibration against 757 observations, comprising 76 material--species/condition series and 24 material--condition cases, yields a pooled in-sample $R^2$ of 0.947 on the $\log_{10}$ scale. The agreement indicates that pore-scale equilibrium interactions, when integrated over an adsorption-active pore volume, can represent much of the observed variation in material-scale uptake. Because species-specific PFAS--wall attraction amplitudes are fitted to the observations, agreement in uptake magnitude alone does not establish that the underlying physical parameters are uniquely identified. The ability to reproduce concentration-dependent isotherm shapes under shared material inputs therefore provides a more informative assessment of the framework.

The calibration results reveal important differences among material groups. Modified clays and the two colloidal activated carbon (CAC) preparations represented by effective pore domains exhibit relatively close agreement, suggesting that a shared effective pore environment combined with species-dependent interfacial interactions can capture their adsorption behavior. In contrast, several carbonaceous adsorbents modeled using reported pore size distributions show larger residuals. These differences cannot be attributed solely to the use of independently constrained pore volumes, because the datasets also differ in experimental sources, observation counts, concentration ranges, and measurement variability. A direct comparison between structurally constrained and unconstrained representations using the same observations would be needed to isolate the influence of pore-volume constraints.

The remaining discrepancies also identify conditions in which the current representation warrants further examination. For example, the pronounced difference between measured and simulated PFBA isotherm slopes on polymer-containing CAC suggests that a constant species-specific attraction amplitude within a shared effective pore domain may not reproduce all concentration-dependent responses. Similarly, the field-soil simulations show larger errors for PFOA than for PFBS and PFOS. These mismatches may reflect unresolved pore accessibility, heterogeneous adsorption environments, experimental uptake conventions, or interactions not explicitly represented by the model. They do not, by themselves, identify a particular missing mechanism. Before introducing additional physical processes, it is therefore important to examine experimental recovery, concentration measurements, mass balance, equilibration, and the consistency of reported uptake definitions.

\subsection{Parameter sensitivity}

An important finding is that close agreement with adsorption measurements does not necessarily imply unique pore-scale parameter estimates. Alternative combinations of pore geometry, size, accessible volume, surface charge, and hydrophobic interaction parameters can yield similar adsorption curves after refitting species-specific attraction amplitudes. The nearly equivalent slit- and cylindrical-pore fits for modified clays illustrate this compensation. Although the two geometries differ in surface-to-volume ratio and total wall charge at a given pore size, adjustments in interfacial interaction parameters can offset their effects on material-scale uptake.

The narrow recalibrated scenario envelopes therefore reflect the flexibility of the parameterized framework rather than small physical uncertainty. In particular, these envelopes should not be interpreted as statistical confidence intervals or independent predictive intervals. The occurrence of selected parameters near the boundaries of the sampled ranges further indicates that inferred parameter values depend on the explored parameter space. Consequently, adsorption measurements alone may be insufficient to distinguish alternative pore structures and interfacial interaction descriptions.

The forward Sobol analysis provides a complementary perspective by varying uncertain inputs without recalibrating the attraction amplitudes. Under the specified exploratory input distributions and model--measurement discrepancy indicator, hydrophobic interaction decay length is the leading contributor to output variance, followed by interaction magnitude and accessible pore volume. This ranking is physically interpretable: decay length determines the spatial extent of wall attraction within a pore, interaction magnitude controls its strength, and accessible volume determines the amount of pore space contributing to material-scale excess. Nevertheless, the sensitivity indices depend on the assumed parameter distributions, the discrepancy definition, and the quantities held fixed. Small indices for other inputs should therefore not be interpreted as evidence that their physical effects are universally negligible.

Together, the recalibrated scenario and forward sensitivity analyses highlight the need for independent constraints on PFAS--wall interactions and aqueous-accessible pore volume. Measurements of pore accessibility, surface charge, and electrolyte-dependent adsorption could help distinguish structural effects from compensating interaction parameters and improve parameter identifiability. Incorporating experimental and digitization uncertainties would provide a more complete assessment of model uncertainty. Comparisons with simpler empirical isotherms under consistent calibration and evaluation protocols would also help establish the explanatory value of the mechanistic formulation \citep{Zeng2021}.

\subsection{Interpretation of fitted PFAS--wall interactions}

The fitted PFAS--wall attraction amplitudes exhibit systematic patterns for several homologous series under the selected model parameterizations. For modified clays, the fitted carboxylate amplitudes generally increase with perfluoroalkyl chain length, while both CAC preparations show increasing sulfonate amplitudes from PFBS to PFHxS and PFOS. These patterns are consistent with the importance of PFAS molecular structure and surface-dependent interactions reported in previous adsorption studies \citep{Higgins2006,Park2020,Saeidi2020}. Related studies of anionic surfactants also highlight the influence of surface chemistry, ionic strength, and hydrophobicity on adsorption \citep{wu2001anionic}.

These trends should nevertheless be interpreted as conditional model results rather than direct measurements of molecular interaction energies. The fitted amplitudes depend on the assigned molecular diameters, excluded volumes, pore representations, surface-charge assumptions, and interaction decay lengths. Different parameter combinations may therefore produce similar apparent homologous trends. Independently constrained molecular properties and systematic adsorption measurements under controlled electrolyte conditions would help determine the extent to which the fitted amplitudes reflect intrinsic PFAS--surface affinity rather than compensation for unresolved model inputs.

\subsection{Implications for environmental transport and remediation}

The upscaled equilibrium adsorption relation provides a potential connection between pore-scale interactions and PFAS retention in porous-media transport models. When adsorption-active pore domains exchange sufficiently rapidly with flowing water, the calculated material-scale uptake can be incorporated into a local-equilibrium storage term \citep{FabregatPalau2026}. With consistent units, the corresponding retardation factor depends on $1+(\rho_b/\theta_w)dq/dC_e$, where $\rho_b$ is the dry bulk density and $\theta_w$ is the volumetric water content. Unlike a constant distribution coefficient, this formulation can represent concentration-dependent equilibrium retention through the derivative of the modeled adsorption isotherm.

However, effective pore sizes inferred from batch adsorption characterize equilibrium storage environments and should not automatically be interpreted as hydraulic pore sizes or mass-exchange timescales. Extending the present formulation to transient transport requires additional information on pore connectivity, water flow, and adsorption kinetics. Existing pore- and Darcy-scale PFAS transport models provide possible routes for incorporating the equilibrium storage relationship \citep{guo2020mathematical,silva2020modified,chen2026coupled}, while pore-network approaches may help represent spatially heterogeneous transport and exchange processes \citep{chen2023pore}. Column experiments and long-term activated-carbon treatment observations would be particularly valuable for assessing whether independently constrained equilibrium parameters remain transferable under dynamic conditions \citep{belkouteb2020removal,Niarchos2022}.

\subsection{Model limitations and future improvements}

Several limitations should be addressed before extending the framework to independent prediction across materials and solution conditions. First, pore size distributions obtained from gas adsorption or other structural characterization methods do not necessarily represent the pore volume accessible to aqueous PFAS. This distinction is particularly important for subnanometer pores, where reported pore widths may approach or fall below the assigned excluded-volume-equivalent molecular diameters (Table S2). Introducing molecular-center exclusion distances and independently measured aqueous-accessible pore volumes would improve the physical consistency of the upscaling calculation.

Second, the present treatment of surface charge and hydrophobic attraction is an effective representation of complex interfacial chemistry. Independent measurements of surface charge, pH dependence, and electrolyte composition would help separate electrostatic effects from possible surface complexation, ion bridging, and solvation contributions. More detailed interfacial dielectric and ion-specific descriptions could be incorporated when supported by molecular simulations or experiments \citep{bonthuis2012,cazade2014nanopores}. For natural soils, particular attention should be given to reconciling experimental uptake-volume conventions and independently characterizing organic-carbon partitioning.

Finally, the current evaluation relies on calibration to existing single-PFAS adsorption measurements. A stronger test of predictive capability would use independently characterized materials and solution conditions, with model parameters fixed before comparison with new observations. Recently reported equilibrium datasets \citep[e.g.,][]{FabregatPalau2026} offer opportunities for such evaluation. 

\section{Conclusions}

We developed an equilibrium upscaling framework that connects pore-scale PFAS adsorption to material-scale uptake in water-saturated porous media. The framework combines a size-modified Poisson--Boltzmann (SMPB) description of electrostatic, hydrophobic, and steric interactions with pore-volume-weighted integration of adsorption excess under common electrochemical potentials. Calibration against 757 observations---spanning 17 porous materials, 10 PFAS compounds, and 9 electrolytes---supports the following conclusions.

\begin{enumerate}
    \item \textbf{Pore-scale adsorption can be linked to material-scale uptake through equilibrium pore-volume integration.} The formulation accommodates both effective pore domains and reported pore size distributions while distinguishing total pore inventory from adsorption excess relative to a bulk-filled reference state. This distinction provides a consistent physical basis for relating pore-scale concentration profiles to mass-normalized adsorption, subject to the experimental uptake convention.

    \item \textbf{The framework reproduces diverse adsorption measurements, but agreement varies among materials.} The pooled in-sample $R^2$ is 0.947 on the $\log_{10}$ scale, with material-level equal-species $\log_{10}$ errors ranging from 0.057 to 0.623. Close fits are obtained for modified clays and effective-domain colloidal activated carbon (CAC) preparations, whereas several carbonaceous adsorbents with reported pore size distributions exhibit larger residuals. These differences highlight both the flexibility of the framework and the importance of structural constraints and compound-specific isotherm shapes.

     \item \textbf{Global sensitivity analysis identifies the most influential model inputs.} The hydrophobic interaction decay length, interaction magnitude, and accessible pore volume are the leading contributors to variance in model--measurement discrepancy under the assumed input distributions. These results highlight the importance of independently characterizing PFAS--wall interactions and accessible pore volume to better constrain model predictions.

    \item \textbf{Recalibrated scenario analysis reveals parameter compensation.} Different combinations of pore structure and surface properties can reproduce similar adsorption behavior when species-specific PFAS--wall attraction amplitudes are refitted, resulting in narrow prediction envelopes. This compensation indicates that agreement with adsorption measurements does not necessarily imply uniquely determined model parameters and highlights the need for additional independent constraints.

\end{enumerate}

Overall, the framework provides a mechanistic basis for interpreting equilibrium PFAS adsorption and developing material-scale storage relationships for transport models. Its predictive transferability remains to be established through independent material characterization and adsorption measurements without case-specific recalibration. Applications to transient transport modeling will additionally require consistent uptake definitions and characterization of mass-exchange kinetics.

\section*{Acknowledgments}
We thank the associate editor and reviewers for their time and constructive comments.


\appendix
\section{Additional single-PFAS adsorption comparisons}\label{app:adsorption}
\renewcommand{\thefigure}{A.\arabic{figure}}
\renewcommand{\theHfigure}{appendix.A.\arabic{figure}}
\setcounter{figure}{0}
The following figures complete the single-PFAS calibration comparisons discussed in the main text: additional compounds on the two CAC preparations and the calcium and sodium-chloride conditions. Experimental source locations and simulation conventions are given in the captions. Supporting parameter and source tables remain in the SI.

\begin{figure}[!htbp]\centering\includegraphics[width=0.992909288\textwidth]{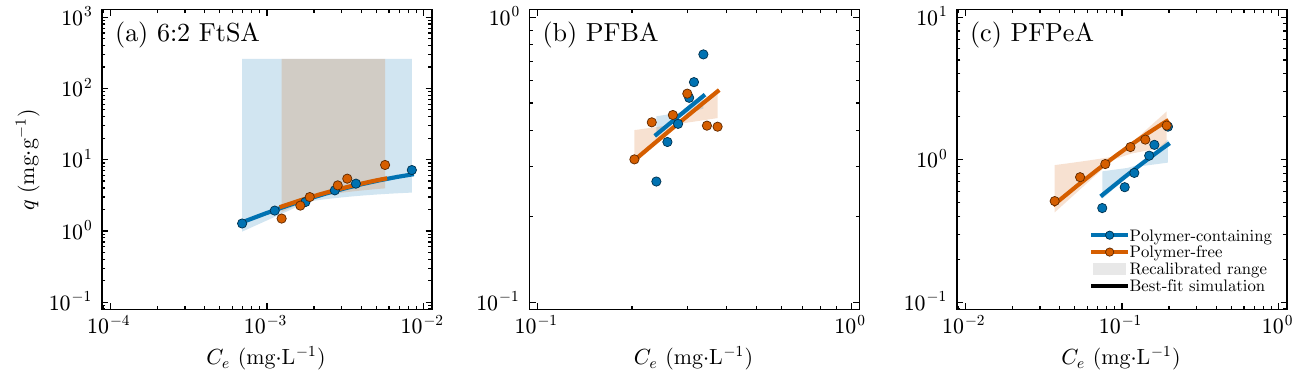}
\caption{Modeling additional single-PFAS CAC measurements from \citet{Hakimabadi2023}. Colors distinguish polymer-containing and polymer-free preparations. Symbols show measurements. Lines show best-fit simulations. Shading indicates the range of adsorption predictions across recalibrated parameter scenarios.}\label{fig:expanded-cac}\end{figure}

\begin{figure}[!htbp]\centering\includegraphics[width=0.781093462\textwidth]{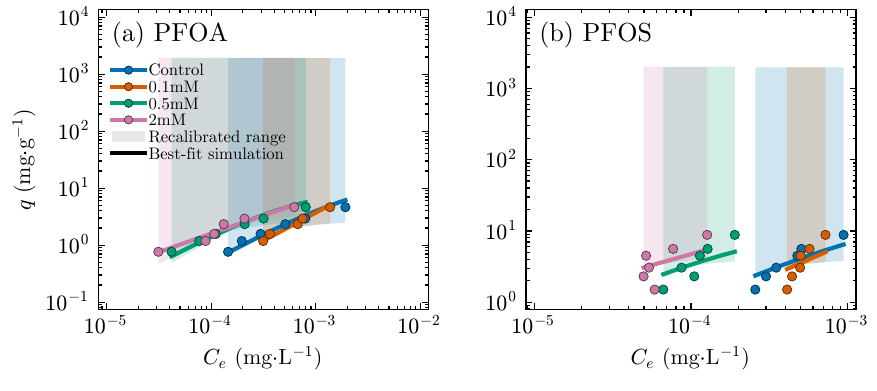}
\caption{Modeling single-PFAS calcium-series measurements from \citet{Hakimabadi2023}. Separate colors identify added calcium concentrations and the associated control. PFOS and PFOA are measured separately. Lines show the condition-specific best fits, and shading shows the recalibrated scenario envelopes.}\label{fig:expanded-ca}\end{figure}

\begin{figure}[!htbp]\centering\includegraphics[width=0.400000000\textwidth]{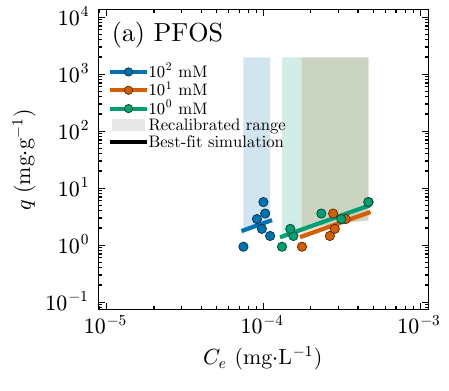}
\caption{Modeling single-PFOS sodium-chloride measurements from \citet{Hakimabadi2023}. Symbols show measurements. Lines show best-fit simulations. Shading indicates the range of adsorption predictions across recalibrated parameter scenarios. The repeated zero-addition control is already represented in Figure~\ref{fig:02}.}\label{fig:expanded-na}\end{figure}


\bibliographystyle{elsarticle-harv}
\bibliography{references}
\end{document}